\documentclass[aps,prx,reprint,superscriptaddress,amsmath,amssymb,longbibliography]{revtex4-2}
\usepackage{graphicx,booktabs,bm}
\usepackage[colorlinks=true,linkcolor=blue,citecolor=blue,urlcolor=blue]{hyperref}
\newcommand{\dd}{\mathrm d}
\newcommand{\R}{\mathbb R}
\newcommand{\E}{\mathbb E}

\newcommand{\D}{\mathcal D}
\newcommand{\U}{\mathcal U}
\newcommand{\ee}{\varepsilon}
\newcommand{\theo}[1]{\par\medskip\noindent\textbf{#1.}\enspace}
\newcommand{\pf}{\par\noindent\emph{Proof.}\enspace}
\newcommand{\qedm}{\hfill$\square$\par}
\newcommand{\paperdoi}[2]{\href{https://doi.org/#1}{#2}}
\newcommand{\arx}[1]{\href{https://arxiv.org/abs/#1}{arXiv:#1}}
\begin{document}
\title{Quantum and classical information costs of resolving entropy production at shocks}
\author{Chuang-Chao Ye}
\affiliation{Origin Quantum Computing Technology (Hefei) Co., Ltd., Hefei, China}
\author{Teng-Yang Ma}
\affiliation{Origin Quantum Computing Technology (Hefei) Co., Ltd., Hefei, China}
\author{Zhao-Yun Chen}
\email[Corresponding author, ]{chenzhaoyun@iai.ustc.edu.cn}
\affiliation{Institute of Artificial Intelligence, Hefei Comprehensive National Science Center, Hefei, China}
\date{December 13, 2026}
\begin{abstract}
A small change in the initial velocity can postpone a shock merger until after an observation window closes. The resulting change in the average rate of entropy loss can remain of order one as the window shrinks.
We determine the cost of estimating this rate for inviscid Burgers flow at fixed absolute accuracy. For a window of duration $h$ and an initial potential of regularity $s\in[1,2]$, the worst-case randomized and quantum query costs for potential values are $\Theta(h^{-1/s})$ and $\Theta(h^{-1/(2s)})$, respectively. A parabolic interpolant expresses the spatially integrated loss of quadratic entropy in terms of a cubic moment of the lengths of lower convex hull faces. We estimate this moment by finding supporting lines at selected labels. For velocity queries with $1<s\le2$, the corresponding costs are $\Theta(h^{-1/(s-1/2)})$ and $\Theta(h^{-1/s})$. The quantum algorithm estimates minima of tilted primitives recursively and allows a controlled delay in detecting mergers. For a diagonal state encoding cell averages, sufficiently fine grids require $\Theta(h^{-2})$ independent copies even with collective measurements. On sufficiently coarse grids distinct rates can give identical states. For a single moving Euler shock, we show how the spatial weight of a detector affects both the smallest attainable mean bias and the number of copies needed for a prescribed success probability.
\end{abstract}
\maketitle

\section{Resolution as a computational parameter}

When two shocks merge, the kinetic energy remains continuous, but its rate of loss can jump. A delay comparable to the window length can therefore change the average loss rate by an amount of order one. We study how the information required to resolve this change depends on the duration of the observation. We fix the initial support, the speed bound, the start of the observation window at $t=1$, and the absolute accuracy of the rate.

For Burgers flow the Hopf--Lax formula identifies the entropy-selected branch beyond characteristic crossing, and the lengths of the Lagrangian intervals absorbed by shocks determine shock strengths \cite{lax,bec,drivas}. We compare queries to the initial potential, queries to its derivative, and samples from a diagonal state encoding cell averages. A potential query gives the integrated velocity up to a chosen point. Measuring the diagonal state in its defining basis yields a random cell index and a sign whose mean depends on the cell average.

Quantum algorithms for Burgers statistics have used the Cole--Hopf transformation \cite{uchida}. Jin and Liu treat viscosity solutions of Hamilton--Jacobi equations by entropy penalization, including algorithms for values and gradients \cite{jin}. A separate approach formulates measure-valued solutions by linear programming \cite{young}. We use a two-variable linear program to find a supporting line of the lower convex hull associated with the discretized Hopf--Lax formula. Our algorithm draws on classical hull constructions, low-dimensional quantum optimization and output-sensitive hull algorithms \cite{seidel,sadakane,fg,ov,das}. The query bound for the entropy loss is independent of the number of hull vertices.

\subsection{Model and results}
Let $U$ vanish outside $[-1,1]$ and be globally Lipschitz with constant at most 8. Write $u_0=U'$ almost everywhere. Denote this class by $\U_1$. To define $\U_s$ for $1<s\le2$, set $\alpha=s-1$ and impose
\begin{equation}
 U\in C^{1,\alpha}([-1,1]),\qquad [U']_{C^{0,\alpha}([-1,1])}\le64.
\label{reg}
\end{equation}
The one-sided values of $u_0$ at $\pm1$ can jump to zero outside. All constants may depend on fixed $s$. The uniform circuit construction assumes that $s$ is a fixed rational number or that the mesh size is supplied. These classes allow both signs of $U$ and enforce zero integrated velocity.

The entropy solution and the target are
\begin{align}
 u_t+(u^2/2)_x&=0,\qquad u(0)=u_0,\\
 E_U(t)&=\tfrac12\int_{\R}u(t,x)^2\,\dd x,\\
 \D_h(U)&=\frac{E_U(1)-E_U(1+h)}{h}.
 \label{def}
\end{align}
Equivalently $h\D_h$ is the mass in the time strip of the nonnegative measure $-\partial_t(u^2/2)-\partial_x(u^3/3)$. There are no fluxes at infinity. All asymptotic bounds are for $h\downarrow0$. We take $h=2^{-k}\le1/16$ and require absolute error at most $\ee=1/32$ with probability at least $2/3$ on every input. This normalization asks for $O(h)$ accuracy in the integrated loss. Fixed accuracy for that integral would eventually allow a trivial estimate.

A classical value query at a dyadic point returns a deterministically rounded signed binary value with absolute error $\le2^{-b}$. The coherent oracle XORs the same word into a target register at a superposition of addresses. The upper bounds use $O_s(\log(1/h))$ bits for addresses and values. The lower bounds allow arbitrary finite precision with a fixed local rounding rule. We count worst-case calls, including inverse calls. Other computation is free in this query model. We discuss a circuit implementation separately. Velocity queries are used only under Eq.~(\ref{reg}), with the interior representative.

\theo{Theorem 1 (potential queries)}
For every fixed $1\le s\le2$, the randomized and quantum query complexities on $\U_s$ obey
\begin{equation}
 R_U=\Theta(h^{-1/s}),\qquad Q_U=\Theta(h^{-1/(2s)}).
 \label{main}
\end{equation}
There is also a construction using $\widetilde O(h^{-1/(2s)})$ oracle calls and as many elementary gates outside the oracle, with polylogarithmic working storage. A tilde hides powers of $\log(1/h)$.

\theo{Theorem 2 (velocity queries)}
For $1<s\le2$,
\begin{align}
 R_u&=\Theta(h^{-1/(s-1/2)}),\\
 Q_u&=\Theta(h^{-1/s}).
 \label{vquery}
\end{align}
The coherent bound counts queries. The algorithm estimates extrema of tilted primitives with progressively finer tolerances during bisection.

\theo{Theorem 3 (commuting state inputs)}
Let $M$ equal cells partition $[-1,1]$ and let $\bar u_j$ be the average velocity in cell $j$. Each copy of the state describes a uniform address and a conditional sign,
\begin{align}
 \rho_U&=\frac1M\sum_{j=1}^M |j\rangle\langle j|\otimes
 \operatorname{diag}(1-p_j,p_j),\nonumber\\
 p_j&=\tfrac12+\bar u_j/32.
 \label{state}
\end{align}
Any joint completely positive trace-preserving (CPTP) operation and measurement are allowed on independent copies. For some constants $0<c_s<C_s$, no finite number suffices for $M\le c_sh^{-1/s}$. For $M\ge C_sh^{-1/s}$ the optimal number is $\Theta(h^{-2})$. The input includes neither a purification nor a coherent preparation unitary.

For example, at $s=2$ the velocity is Lipschitz in the interior. The randomized and quantum costs scale as $h^{-1/2}$ and $h^{-1/4}$ for potential queries, compared with $h^{-2/3}$ and $h^{-1/2}$ for velocity queries. The copy result refers to the particular linear, positive representation in Eq.~(\ref{state}). Section~\ref{euler} changes the physical system and studies uniform mean bias for a single moving Euler shock.

\section{From entropy solutions to supporting lines}
\subsection{Stability in the primitive}
Set
\begin{equation}
 S_t U(x)=\inf_{y\in\R}\left[U(y)+\frac{(x-y)^2}{2t}\right].
 \label{hopf}
\end{equation}
Then $u(t,\cdot)=\partial_x S_t U$ a.e. \cite{lax,bec}. This selects an entropy solution at all positive times. The map $U\mapsto S_t U$ is nonexpansive in the uniform norm. Subtracting $x^2/(2t)$ from $S_t U$ leaves an infimum of affine functions. Thus $\partial_x u\le1/t$ in distributions. These two facts control the rate without tracking individual shocks.

First suppose that both potentials $V,W$ are nonnegative and vanish outside $[-A,A]$. Their evolved potentials vanish there too. The positive variation of each velocity is at most $2A/t$ and the total variation is at most $4A/t$ because each velocity returns to zero. Integrating by parts in the sense of bounded variation (BV) gives
\begin{align}
 E_V(t)-E_W(t)
 &=-\tfrac12\int(S_tV-S_tW)\,\dd_x(u_V+u_W),\nonumber\\
 |\D_h(V)-\D_h(W)|&\le \frac{8A}{h}\|V-W\|_\infty.
 \label{stability}
\end{align}
The examples in the lower-bound construction attain the factor $h^{-1}$ up to constants. The estimate does not require small variation of the initial velocities.

For potentials that take negative values, we enlarge the spatial domain by a fixed amount. Add a known potential $B$ equal to 10 on $[-32,32]$ and zero for $|y|\ge48$. In between, use $10(1-3r^2+2r^3)$ with $r=(|y|-32)/16$. Then $V=U+B\ge0$, $\|B'\|_\infty<1$ and $\|B''\|_\infty\le60/256$ a.e. The two remote velocity pulses evolve without shocks throughout the window since the characteristic map $y+tB'(y)$ is strictly increasing. Their energy is constant. The solution from $U'$ is supported in $[-1-8t,1+8t]$ by finite propagation. The three supports remain disjoint, so the sum solves the equation and entropy inequalities locally and hence globally. Uniqueness gives $\D_h(V)=\D_h(U)$. Thus $A=48$ always suffices. For a nonnegative potential one can set $A=1$ directly.

\subsection{An interpolant adapted to the observation time}
Use a mesh on $[-A,A]$ with dyadic spacing $d=2^{-j}$ and vertices $y_i$ including $\pm1$. Let $v_i$ be nonnegative approximations to $V(y_i)$ of accuracy $\xi$, with the two outer values fixed at zero. On each cell define
\begin{equation}
 W(y)=\operatorname{lin}_i\big(v_i+y_i^2/2\big)(y)-y^2/2,
 \label{interp}
\end{equation}
where $\operatorname{lin}_i$ interpolates consecutive nodal entries. Extend $W$ by zero outside $[-A,A]$. On $[y_i,y_{i+1}]$ the quadratic correction to ordinary interpolation is $(y-y_i)(y_{i+1}-y)/2\ge0$. Thus $W\ge0$. By integrating the H\"older bound on the derivative, or by the Lipschitz bound at $s=1$,
\begin{equation}
 \|W-V\|_\infty\le C_s d^s+\xi+d^2/8 .
 \label{interperr}
\end{equation}
The same estimate holds for nonuniform grids using maximum spacing when all breaks of regularity are nodes. Selecting $d\asymp h^{1/s}$, $\xi\asymp h$ with sufficiently small prefactors makes the error in Eq.~(\ref{stability}) at most $\ee/3$.

For $t\ge1$, $W(y)+y^2/(2t)$ is concave on each mesh cell. Hence in Eq.~(\ref{hopf}) with $|x|\le A$ a minimizer may be chosen among nodes. The exterior contributes at most the two endpoint candidates to this minimization. Define the heights
\begin{equation}
 a_i(t)=v_i+y_i^2/(2t)
\end{equation}
and form the lower convex hull of $(y_i,a_i(t))$. We merge consecutive collinear faces. If $[y_i,y_j]$ is such a maximal face, its slope times $t$ is a shock position
\begin{equation}
 x_{ij}(t)=t\frac{a_j(t)-a_i(t)}{y_j-y_i}.
 \label{pos}
\end{equation}
All shock positions lie in $[-A,A]$ because at $x=\pm A$ the corresponding endpoint is the unique minimizer. Between shocks the velocity equals $(x-y_i)/t$ for the active node. The traces across the face differ by $(y_j-y_i)/t>0$. The shock travels with the mean trace velocity, either by differentiating Eq.~(\ref{pos}) or by Rankine--Hugoniot.

The flux of the quadratic entropy across a jump $u_->u_+$ gives a loss $(u_--u_+)^3/12$. More generally, with $\chi(u,\zeta)=\mathbf{1}_{\zeta<u}-\mathbf{1}_{\zeta<0}$, the kinetic equation $\chi_t+\zeta\chi_x=\partial_\zeta m$ has the nonnegative contribution \cite{lpt}
\begin{align}
 m_{ij}={}&\tfrac12(u_--\zeta)(\zeta-u_+)
 \mathbf{1}_{u_+<\zeta<u_-}\,\delta_{x=x_{ij}(t)} .
 \label{kinetic}
\end{align}
On $u_+<\zeta<u_-$, the coefficient of the shock measure in $\partial_\zeta m_{ij}$ is $(u_-+u_+)/2-\zeta$. Integrating $m_{ij}$ itself over $\zeta$ gives the entropy loss $(u_--u_+)^3/12$ per unit time.

Write $\ell$ for the horizontal lengths of the maximal faces. Then
\begin{equation}
 G(t)=\sum_{\rm faces}\ell^3,\qquad
 \D_h(W)=\frac1{12h}\int_1^{1+h}t^{-3}G(t)\,\dd t .
 \label{hull}
\end{equation}
The same loss follows by grouping the endpoint terms of the energy integrals at a shock between labels $y_i$ and $y_j$. With $\ell=y_j-y_i$ and $v=(v_j-v_i)/\ell$, the position is $(y_i+y_j)/2+tv$. Its contribution to the energy is
\begin{equation}
 \frac{(tv+\ell/2)^3-(tv-\ell/2)^3}{6t^2}
 =\frac{\ell v^2}{2}+\frac{\ell^3}{24t^2}.
\end{equation}
The outer endpoint terms vanish. While the faces stay fixed, only the last term varies in time. Its negative derivative gives the integrand of Eq.~(\ref{hull}) before division by $h$.

Each triple of nodes changes orientation at most once as a function of $1/t$ because the quadratic function is strictly convex. Changes occur at finitely many times. The energy is continuous there by the variational formula and dominated convergence away from the finite set of tie positions. Integrating on the intervening intervals proves Eq.~(\ref{hull}) without omitting a singular time contribution.

\subsection{Sampling the cubic moment}
If an interior node is on or above a chord at $t_0$, it is strictly above that chord at any $t>t_0$. Subtracting a positive multiple of $y^2$ increases the height relative to the chord. The partition into maximal faces therefore only coarsens. In particular $G(t)$ is nondecreasing and bounded by $L^3$ for $L=2A$. The product $t^{-3}G(t)$ has variation at most $2L^3$.

At fixed time and an interior label $z$ off the grid, let $\ell_t(z)$ be the length of the maximal face above $z$. Then
\begin{equation}
 G(t)=\int_{-A}^{A}\ell_t(z)^2\,\dd z .
 \label{label}
\end{equation}
The step function in Eq.~(\ref{label}) has variation at most $2\sum\ell^2\le2L^2$. For $m$ equal subintervals, a tagged Riemann rule errs by at most the mesh width times the variation. Choose a rational tag inside each label subinterval avoiding all nodes, and midpoint tags in time. The combined absolute error in Eq.~(\ref{hull}) is at most $L^3/(3m)$. We require $m\ge L^3/\ee$, independent of $h$. The resulting constant grows with the padded length $L$, so the asymptotic exponent alone gives little indication of the cost at moderate resolution.

\section{A support-line algorithm}
\label{lp}
\theo{Lemma 1}
For $n$ ordered nodes with distinct abscissas and rational heights, the maximal lower face spanning an off-grid $z$ can be found with $O(\sqrt n)$ quantum height queries at constant failure probability, including collinear configurations. For data of bit length $b$, a different implementation uses $\widetilde O(\sqrt n)$ queries and $\sqrt n\,\operatorname{poly}(b,\log n)$ gates if $b=O(\log n)$ and abscissas are efficiently generated.

\pf Maximize the intercept $q$ at $z$ of a supporting line of slope $p$,
\begin{equation}
 q\le a_i-p(y_i-z)\quad(1\le i\le n).
 \label{LP}
\end{equation}
Keep the two extreme nodes permanently. The upper boundary of the feasible set is a concave piecewise affine function of $p$, tending to $-\infty$ on both sides. Its maximizer is unique because no segment is horizontal. At least one tight constraint on each side of $z$ defines the optimum. This remains true for every subset containing the two endpoints.

Process a uniformly random permutation of the other nodes by the incremental rule of Seidel \cite{seidel}. With a fixed prefix optimum, search the remaining indices in the current block for the first violated constraint, by quantum minimum finding with a sentinel \cite{dh}. The skipped constraints leave the optimum unchanged. A violating constraint $j$ must be tight at the new optimum. Otherwise a small displacement toward the old optimum would remain feasible and increase the intercept. If $y_j<z$, maximizing $q$ on its line selects
\begin{equation}
 p=\min_{i\ \text{earlier},\ y_i>y_j}
       \frac{a_i-a_j}{y_i-y_j}.
\end{equation}
For $y_j>z$ take the maximum over earlier $y_i<y_j$. The earlier set includes the permanent nodes and all skipped indices. The update requires a single minimum or maximum. After the final prefix, find the leftmost and rightmost tight nodes by two more extrema. This last step handles more than two ties.

To bound the failure probability and the number of queries, divide the permutation positions into blocks $2^r\le j<2^{r+1}$ and truncate the last block, indexed by $J$, at the end of the permutation. Given an unordered prefix of size $j$, removing its last random node can change the optimum only if that node belongs to a chosen defining pair. The probability is at most $2/j$. Thus on the exact path the expected number of subroutine calls in each block is bounded by a constant, including the final unsuccessful search. Give each call error $c\,2^{-(J-r)/2}$ and the two final extrema error $c$. A union bound up to the first failure, averaged over the permutation, costs $O(c)$. Fixed-budget minimum finding with repetition costs $O_c(2^{r/2}(1+J-r))$ per call. The expected sum along the exact path is $O_c(\sqrt n)$. The algorithm stops and reports failure if the query count exceeds a sufficiently large constant multiple of $\sqrt n$. Markov's inequality and the first-failure bound yield any prescribed constant success probability. The permutation is independent of the input. Coherent lookup into its description is free only for this query count.

For small working storage, bisect $p$ on an interval containing all pair slopes. At each step find the minimum of the right-hand sides in Eq.~(\ref{LP}) and the two extreme active indices. If they straddle $z$, stop. Otherwise the common sign of the active slopes specifies the half containing the optimum. All pair slopes have rational bit length $O(b)$, so an initial interval of radius $2^{O(b)}$ and $O(b)$ bisections isolate the crossing to less than the separation of distinct slopes, at least $2^{-O(b)}$. Active lines at the final two bracketing values meet at the optimizer. One more extremal search at that exact rational slope resolves ties. All predicates use rational comparisons by cross multiplication. Amplification over the $O(b)$ calls and reversible arithmetic give the stated gate and space bound. This implementation avoids the random permutation table.\qedm

Together Eqs.~(\ref{stability})--(\ref{label}) and Lemma 1 give the upper bounds in Theorem 1. Each height requires a constant number of primitive calls including uncomputation. Choose powers of two for mesh refinements and quadrature sizes, and tags of $O(\log n)$ bits. There are $m^2$ searches for faces. A failure budget below $1/(4m^2)$ per face is constant in $h$. Rational summation or rounding to absolute error $\ee/3$ suffices. Classically one reads all $n=O(h^{-1/s})$ knots once and builds each hull by a monotone scan. Neither algorithm requires prior knowledge of the hull vertices.
\section{A delayed merger and the query lower bound}
\label{collapse}
Let $U_*(y)=(1-y^2)/2$ on $[-1,1]$, extended by zero. For $t<1$ the characteristics starting in the interior compress as $x=(1-t)y$. At $t=1$ a whole interval collapses. For $t>1$ the reference solution has one central shock with jump $2/t$.

\begin{figure}[t]
\centering
\includegraphics[width=\columnwidth]{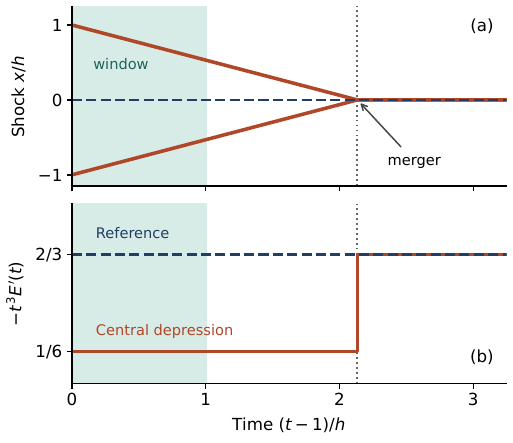}
\caption{A delayed merger at $h=1/32$. The dashed curve is the reference. The solid curves correspond to Eq.~(\ref{interp}) with values $0,1/2-h,0$ at $-1,0,1$. (a) Shock positions $x=\pm[ht-(t-1)/2]$ until $t=(1-2h)^{-1}$, followed by a single stationary shock. (b) The scaled entropy loss rate jumps from $1/6$ to $2/3$. The shaded measurement interval ends before the merger.}
\label{fig:collapse}
\end{figure}

\theo{Lemma 2 (gap in the rate)}
Consider a nonnegative Lipschitz potential $U=U_*+g$ vanishing outside $[-1,1]$. Suppose $g\ge0$ on $1/4\le|y|\le1$. If $g\ge0$ throughout, then
\begin{equation}
 \D_h(U)=\frac{1-(1+h)^{-2}}{3h}>\tfrac12.
 \label{high}
\end{equation}
If $g(y_*)\le-h$ somewhere in $(-1/4,1/4)$, then
\begin{equation}
 \D_h(U)\le25/96 .
 \label{low}
\end{equation}

\pf In the first case only the endpoints can minimize the tilted height when $t>1$ and $|x|\le1$. Indeed the transformed height at $x=0$ is
\begin{equation}
 U(y)+\frac{y^2}{2t}=\tfrac12+g(y)-\frac{t-1}{2t}y^2 .
 \label{flat}
\end{equation}
It lies above the horizontal chord joining the endpoints. Linear tilting in $x$ preserves this comparison with the chord. Equation~(\ref{high}) follows by integrating the cubic jump law.

For the second case, approximate by Eq.~(\ref{interp}) on arbitrarily fine meshes containing $y_*$ with exact nodal values. For every $t\in[1,1+h]$ the nodal minimum of Eq.~(\ref{flat}) is at most $1/2-h$. Outside the central interval all nodes have height at least $1/2-h/2$. Thus every minimizer at zero slope lies in $(-1/4,1/4)$. One endpoint of the exposed set gives a lower hull vertex there even in a tie. No maximal face can have length greater than $5/4$. Hence $G(t)\le(5/4)^2\sum\ell=25/8$. Equation~(\ref{hull}) yields Eq.~(\ref{low}), and Eq.~(\ref{stability}) passes it to the limit at fixed $h$.\qedm

Figure~\ref{fig:collapse} illustrates the delay for a single central depression. Lemma 2 bounds the total entropy production over all shocks, irrespective of their number and positions. The gap in the average rate is of order one, although the integrated losses differ by only $O(h)$.

\subsection{Primitive lower bound and the instantaneous limit}
For $h$ sufficiently small that $N\ge1$, place $N=\lfloor h^{-1/s}/8\rfloor$ intervals of radius $r=1/(4N)$ with disjoint interiors in $[-1/4,1/4]$, with centers $c_j$. For a bit string with at most one marked index take
\begin{equation}
 g(y)=-h\sum_{j=1}^N b_j\psi((y-c_j)/r),\quad
 \psi(v)=(1-v^2)_+^2 .
 \label{notch}
\end{equation}
Here $w_+=\max(w,0)$. The profile has bounded first derivative and its derivative is Lipschitz with constant 8. Since $h/r^s\le1$, all sufficiently small $h$ give members of $\U_s$. The derivative bound follows from $\|\psi'\|_\infty\le2$ and the H\"older bound from $|\psi'(v)-\psi'(w)|\le\min(4,8|v-w|)$. The potential remains nonnegative. For the asymptotic regime one may take dyadic $N$ within a factor of two of the displayed choice, so all centers and radii admit short binary descriptions.

An arbitrary point query uses at most one unknown bit and at most two bit queries coherently including erasure. The two cases of Lemma 2 distinguish the all-zero string from a string with a single marked position. A randomized algorithm must inspect $\Omega(N)$ positions by averaging over a uniform mark. Quantum search requires $\Omega(\sqrt N)$ queries \cite{bbht}. These lower bounds complete Theorem 1. Taking one fixed-width depression of depth $h$ also proves sharpness of the $h^{-1}$ modulus in Eq.~(\ref{stability}).

For the instantaneous rate, defined here as $\limsup_{\tau\downarrow0}\D_\tau$, no finite number of queries suffices uniformly over the input class at the same accuracy. The unperturbed potential and each potential with a single depression satisfy Eqs.~(\ref{high}) and (\ref{low}), respectively, for every $0<\tau\le h$. Taking the upper limit preserves the separation. Since $N$ can be arbitrarily large, the search lower bound diverges. At any fixed positive window length, Eq.~(\ref{main}) gives a finite bound.

\section{When the input is velocity}
\label{velocity}
\subsection{Uniform integration upper bounds}
For the interpolation argument we need the primitive at each mesh node to accuracy $\eta=c h$ for a sufficiently small constant $c$. Errors of order $h$ in successive cell integrals can accumulate over a long prefix. The randomized algorithm controls the errors of all prefix integrals simultaneously. The quantum algorithm estimates only the minima needed for the merger test. We use quadrature for smooth functions, quantum mean estimation and maximal inequalities \cite{novak,heinrich,bhmt}.

For a randomized algorithm divide $[-1,1]$ into $K$ equal strata and take one independent uniform point in each. Use the stratum length times its sample as the integral estimate. The sum of variances is $O(K^{-1-2\alpha})$. Kolmogorov's maximal inequality controls the largest absolute centered prefix error by $O(K^{-1/2-\alpha})$ at constant confidence. Dyadic uniform points on a sufficiently fine midpoint subgrid change all expectations by $O(\eta)$ because of H\"older continuity. Arbitrarily small prefactors are available at $O_s(\log(1/h))$ precision. Choose $K$ a power of two of order $h^{-1/(\alpha+1/2)}$ and align the coarser interpolation mesh with these strata. This proves the upper bound for $R_u$.

For the quantum upper bound, consider first an interval of length $r$. The integral of $u_0$ over this interval can be estimated to absolute error $\delta$ at constant confidence with
\begin{equation}
 O_s(1+r\delta^{-1/s})
 \label{block}
\end{equation}
queries. To see this, partition into $K$ equal pieces of length $r/K$ and read one anchor value on each piece. The residual from the piecewise constant approximation is bounded by $C(r/K)^\alpha$. Quantum mean estimation of the residual on an arbitrarily fine dyadic subgrid needs $O(1+r^{1+\alpha}K^{-\alpha}/\delta)$ calls, using the anchor on the same piece and a rescaling to $[0,1]$. The anchor may be queried coherently again. Taking $K$ dyadic of order $1+r\delta^{-1/s}$ proves Eq.~(\ref{block}). Rounding the oracle and the residual average sufficiently finely costs logarithmically many bits. A comparator with a uniform ancillary index implements a probability to the required precision.

\subsection{Minimizing a tilted primitive}

\theo{Lemma 3}
Let $I=[l,l+r]\subset[-1,1]$ have dyadic endpoints. For any nonempty finite set of prescribed dyadic nodes $z_i\in I$ and known rational offsets $c_i$, approximate
\begin{equation}
 v=\min_i\left(c_i+\int_l^{z_i}u_0(y)\,\dd y\right)
 \label{minimum}
\end{equation}
to error $\delta$ with probability at least $9/10$. The cost in coherent velocity queries is $O_s(1+r\delta^{-1/s})$, independent of the number of nodes. The bound treats manipulation of the known data as free.

\pf We combine quantum recursion \cite{divide} with a tail quantile of a noisy, real-valued sampler \cite{hamoudi,gao}. When $C_s r^s\le\delta/2$, one anchor at $l$ gives an affine primitive with error at most $\delta/2$ by Eq.~(\ref{reg}). Minimize the resulting list directly. Otherwise split $I$ into $B$ equal children for a fixed large power of two $B$, assigning boundary nodes consistently. Choose one child uniformly at random. Add the integral from $l$ to its left endpoint, estimated by Eq.~(\ref{block}), to the recursive minimum relative to that endpoint. Use error $\delta/4$ for each term. Repeat each solver independently $O(\log B)$ times and take a median to give failure probability at most $B^{-4}$ per term. Reserve $\delta/4$ for finite arithmetic. An empty child reports a fixed value above every possible minimum, available from $|u_0|\le8$ and the offsets. If $Y$ denotes the resulting value, then
\begin{align}
 \Pr(Y\le v+\delta)&\ge(1-2B^{-4})/B,\nonumber\\
 \Pr(Y<v-\delta)&\le2B^{-4}.
\end{align}
The first inequality uses one minimizing child. The second averages over the choice of child. Neither inequality requires all leaf estimates to be accurate simultaneously.

For $X=-Y$ define $Q_X(p)=\sup\{x:\Pr(X\ge x)\ge p\}$. The quantile algorithm of Ref.~\cite{hamoudi}, Theorem 11 (Theorem 3.4 in the arXiv version), with $p=1/(2B)$ gives a number between $Q_X(p)$ and $Q_X(c p)$ with probability $9/10$ using $O(\sqrt B)$ calls to the sampler and its inverse, for an absolute $0<c<1$. Choose $B$ so $2B^{-4}<cp$. Both quantiles are in $[-v-\delta,-v+\delta]$, even in the presence of atoms. Negating the quantile estimate therefore recovers $v$ to accuracy $\delta$. The bounded-query procedures can be purified by deferring measurements, keeping branch records and padding to worst-case budgets. The quantile procedure allows work registers, and controlled XOR queries have constant overhead.

Writing $T$ for the worst query count, we obtain
\begin{align}
 T(r,\delta)&\le C_s\sqrt B\log B\big[
 1+r\delta^{-1/s}\nonumber\\
 &\hspace{32mm}+T(r/B,\delta/4)\big].
\end{align}
Above the stopping scale $r\delta^{-1/s}$ is bounded below by a positive constant. Passing to a child multiplies this quantity by $4^{1/s}/B$. Sum the nonrecursive costs over internal levels, absorbing the constant cost of terminal children into their parents. The sum is geometric when $C_s4^{1/s}\log B/\sqrt B<1/2$, which fixes $B$ independently of $\delta$. Depth is logarithmic. For the meshes used in the merger test, even the smallest tolerance is bounded below by a fixed power of $h$. Dyadic integration grids and oracle precision thus require $O_s(\log(1/h))$ bits. This proves the query claim without a bound on total workspace.\qedm

\subsection{Resolving mergers by allowing a short delay}

Take the exact padded nodal values $v_i=V(y_i)$ as mathematical reference in Eq.~(\ref{interp}). The algorithm accesses these values through minima over subsets of nodes. On any subset of indices, the minimum of $a_i(t)-p y_i$ to tolerance $\delta$ costs $O_s(1+\delta^{-1/s})$ queries by Lemma 3 on $[-1,1]$. Padding and all exterior values are known. This implements the following robust test, including when the true hull has collinear points.

At a fixed $t$ the volume of triples of labels in $[-A,A]^3$ contained in one maximal face equals $G(t)$. Enumerate triples of an equally weighted grid of $m$ tags, one per cell of width $d_0=L/m$, avoiding nodes. Let $a,b$ be the extreme tags of a triple. Choose small fixed positive dyadic constants $\eta,\rho$ with $d_0\le\eta<L/8$ and $\rho\le1$. Accept if $b-a<4\eta$. Otherwise form
\begin{align}
 l(p)&=\min_{y_i\le a}(a_i(t)-p y_i),\nonumber\\
 r(p)&=\min_{y_i\ge b}(a_i(t)-p y_i).
\end{align}
The difference $l(p)-r(p)$ increases by at least $(b-a)\Delta p$ under an increment $\Delta p>0$. It has a unique zero $p_*$ in an interval of length $O_A(1/\eta)$ determined by the uniform bound on the heights. At this slope the outer supporting line passes through nodes $y_L\le a$ and $y_R\ge b$. Set
\begin{align}
 \tau&=\rho h\eta^2/16,\nonumber\\
 g&=\min_{a+\eta\le y_i\le b-\eta}
 \{a_i(t)-p_*y_i\}-l(p_*).
\end{align}
If there are no middle nodes, accept the triple. Otherwise estimate $g$ to $\tau/4$ and accept when the estimate is at least $-\tau/2$.

Bisection evaluates both outer minima at the midpoint of a bracket of width $w$ with errors at most $\eta w/16$. If the estimated difference exceeds $\eta w/8$ in magnitude, keep the half given by its sign. Otherwise the root lies in the central half by the slope lower bound. Stop at $w\le\tau/(16A)$. Each minimum is $A$-Lipschitz in $p$, so two final estimates of precision $\tau/16$ suffice for the gap. At a step with $j$ halvings left, assign failure probability proportional to $2^{-j}$, including a fixed budget for the final estimates. Median repetition multiplies the cost by $O(1+j)$. Relative to the finest scale the powers sum as $\sum_{j\ge0}(1+j)2^{-j/s}<\infty$. The additive unit costs over $O(\log(1/h))$ steps are also absorbed. Thus each test costs $O_s(h^{-1/s})$ at any fixed confidence.

On the event of successful estimates every same-face triple passes. Conversely, in a passing long triple each middle node lies at most $\tau$ below the chord joining the two outer contacts. At time $t'=t+\rho h$ its height relative to the chord of those same nodes has increased by
\begin{equation}
 \frac{\rho h}{2tt'}(y_i-y_L)(y_R-y_i)
 \ \ge\ \rho h\eta^2/8 ,
\end{equation}
since $tt'\le4$. No node in the trimmed interval can be a lower hull vertex at $t'$. Thus $[a+\eta,b-\eta]$ lies in a single later face of length at least $2\eta$. The original three tags are in its expansion by $\eta$ on both sides.

Let $V_{\rm acc}(t)$ be the accepted fraction times $L^3$. For a face of length $\ell$ containing $k$ tags, $|kd_0-\ell|\le2d_0$. Since both the discrete lengths $kd_0$ and the true lengths $\ell$ sum to $L$, their sums of cubes differ by at most $6d_0L^2$. In the upper bound sum $(\ell+2\eta+2d_0)^3$ only over later faces of length $\ell\ge2\eta$. The increase is $O(\eta\sum\ell^2)$. Short triples contribute $O(L(\eta+d_0)^2)$ by fixing the first tag. Therefore
\begin{align}
 G(t)-6d_0L^2&\le V_{\rm acc}(t)\nonumber\\
 &\le G(t+\rho h)+O(\eta L^2).
\end{align}
Average with weights $t^{-3}/12$ over $m$ midpoint times. The bounding sums incur quadrature errors $O(L^3/m)$ by variation. The integrated shift divided by $h$ is at most $\rho L^3$ by monotonicity. Choose $\rho,\eta$ small and then $m$ large, all independent of $h$, for total error $\le\ee/3$ here. Interpolation and final rounding use the remaining two thirds. A union bound over at most $m^4$ tests costs only a constant in $h$. This proves the coherent upper bound in Theorem 2. The enumeration is independent of $h$ because the required accuracy of the rate is fixed.

\subsection{Encoding approximate counting in the initial velocity}
We embed approximate counting directly in the velocity while preventing the integrated deviations from producing spurious deep minima outside the center.

Let $P(r)$ be zero on $[0,1/8]$ and $[3/4,1]$, and $1/32$ on $[1/4,1/2]$. Use the cubic transition $3z^2-2z^3$ in the affine coordinate increasing from 0 to 1 on the first intervening gap and decreasing on the second. Divide $[1/4,1/2]$ into $n$ intervals of width $w=1/(4n)$ and left endpoints $l_i$. Let $\phi(z)=4z(1-z)$ on $[0,1]$, zero elsewhere. For signs $\sigma_i\in\{-1,1\}$ define
\begin{align}
 q(r)&=w^\alpha\sum_{i=1}^n\sigma_i\phi((r-l_i)/w),\nonumber\\
 g(y)&=P(|y|)+\int_{|y|}^1 q(r)\,\dd r.
 \label{count}
\end{align}
Take $U=U_*+g$ on $[-1,1]$ and zero elsewhere. A velocity query uses only the sign of the local interval, also on the reflected side. To make the scale factors rational, one may replace $w^\alpha$ by a dyadic value in $[w^\alpha/2,w^\alpha]$ throughout and decrease the fixed constants in the choices of $n$ below.

The derivative of $P$ has norm at most $3/8$ and Lipschitz constant at most 12. On an individual interval $q$ has H\"older seminorm at most 4. Across intervals the vanishing at each boundary gives at most 8 by the triangle inequality. Reflection changes the derivative's sign across zero where the profile is flat in a neighborhood. The total derivative and its seminorm, including $U_*'$, satisfy Eq.~(\ref{reg}) and the speed bound. Uniformly over all signs, $|\int_r^1 q|\le n w^s=O(n^{-\alpha})$, so the barrier dominates on $1/4\le|y|\le1/2$ for large $n$. Beyond $1/2$ the integral vanishes and $P\ge0$. On $|y|\le1/4$ the added integral is constant,
\begin{equation}
 \Delta=\tfrac23 w^s\sum_i\sigma_i .
\end{equation}
Thus $U$ remains nonnegative. For $\Delta\ge0$ the first case of Lemma 2 applies, whereas $\Delta\le-h$ gives the second case.

With even $n\asymp h^{-1/s}$, choosing the fixed prefactor small enough, the Hamming weights $n/2$ and $n/2-1$ of plus signs yield the required gap. The quantum lower bound for neighboring central weights is $\Omega(n)$ \cite{nw}. For randomized queries choose even $n\asymp h^{-1/(s-1/2)}$ with small prefactor and compare weights $n/2$ and $n/2-\lceil\sqrt n\rceil$. Under uniform strings of either weight, each new adaptive query samples without replacement. Before $cn$ distinct queries for $c<1/8$, both conditional probabilities stay bounded away from 0 and 1 while their difference is $O(n^{-1/2})$. The chain rule bounds transcript relative entropy by $O(c)$ including any independent random seed. Taking $c$ small and applying Pinsker's inequality rules out success $2/3$ in both cases. This proves Theorem 2.

\section{What a channel can recover from copies}
\label{copies}
For a uniform grid with $M\le c_s h^{-1/s}$ a central cell has room for one bump in Eq.~(\ref{notch}) strictly inside it. In detail, select the largest intersection of a cell and $[-1/4,1/4]$. Its length is at least $1/(2M)$ by averaging. A radius $1/(8M)$ fits and satisfies $h/r^s\le1$ for sufficiently small $c_s$. The primitive agrees with the unperturbed one at every knot. Every cell average is therefore identical. Lemma 2 gives distinct targets, so the same state on any number of copies cannot meet the success requirement for both inputs.

On a fine grid, measuring each copy in its defining basis gives an address $j$ and sign $Z=\pm1$. For the right endpoint $x_k=-1+2k/M$ of cell $k$ one has
\begin{equation}
 U(x_k)=32\E\big[Z\mathbf{1}_{j\le k}\big].
\end{equation}
For each sign $z$, define a random index equal to the observed address when $Z=z$ and to $M+1$ otherwise. Its cumulative distribution up to $k\le M$ gives the joint probability of $Z=z$ and $j\le k$. The Dvoretzky--Kiefer--Wolfowitz inequality \cite{massart} and a union bound give uniform primitive accuracy $c h$ with $O(h^{-2})$ samples, independently of $M$. The endpoints are set to zero. Apply Eqs.~(\ref{stability})--(\ref{interperr}) on the grid, padding where needed. Estimates can be clipped at zero after padding. Reserve $\ee/3$ for final rounding to a finite output alphabet. This measurement followed by classical processing is a CPTP map to a classical output register.

For the converse, compare $U_*$ with $U_*-h\psi(4y)$ for sufficiently small $h$. The velocity difference is at most $8h$ uniformly, including all cell averages. Consequently the probabilities in Eq.~(\ref{state}) stay in $[1/4,3/4]$ and differ by at most $h/4$. Their one-copy relative entropy is $O(h^2)$, uniformly in $M$. The states commute, and a measurement on copies induces a stochastic map from the product eigenbasis. Additivity of relative entropy and Pinsker's inequality bound the total variation of any output distributions by $O(\sqrt m h)$ on $m$ copies. Distinguishing the alternatives of Lemma 2 requires variation at least $1/3$. This proves Theorem 3.

The affine dependence of the sign probabilities on the cell averages makes the empirical prefix sums unbiased estimators of the potential at the grid points. The nonlinear step is the subsequent evaluation of the entropy loss from these estimates.
\section{Positive readout for a compressible Euler shock}
\label{euler}
For a single moving Euler shock we study how the spatial weight of a detector affects the bias of its mean output and the number of copies needed to estimate its response with high probability.

Use the ideal-gas Euler equations in one dimension with $\gamma=7/5$ and conserved variables $(\rho,\rho v,\mathcal E)$, where $\mathcal E=p/(\gamma-1)+\rho v^2/2$. In the frame of a stationary normal shock choose the primitive states \cite{toro}
\begin{equation}
 (\rho,v,p)_L=(1,2,5/7),\qquad
 (\rho,v,p)_R=(8/3,3/4,45/14).
\end{equation}
Both densities and pressures are positive. The common mass flux is $j=2$, momentum flux is $33/7$, and total specific enthalpy is $9/2$. The left sound speed is 1 and the right is $3\sqrt3/4$, so the first characteristic family satisfies the compressive Lax inequalities. The specific entropy $S=\log(p/\rho^\gamma)$ increases by $\Delta S=\log[(9/2)/(8/3)^{7/5}]>0$.

Add to both velocities the same shift $a\in[-1,1]$, recomputing $\mathcal E$ accordingly. The shock follows $x=at$. Physical entropy production is the positive measure
\begin{equation}
 \mu_a=\partial_t(\rho S)+\partial_x(\rho v S)
     = j\Delta S\,\delta_{x=at}\,\dd t.
\end{equation}
For a spatial weight $w$ on the open unit cell define
\begin{equation}
 F_w(a)=\frac{1}{j\Delta S}\int_{0<t<1,\,0<x<1} w(x)\,\dd\mu_a .
\end{equation}
For $\beta\ge0$ take $w_\beta(x)=(1+\beta)x^\beta$. The unweighted detector $w_0=1$ yields $\mathbf{1}_{a>0}$ because the boundary is excluded. For $\beta>0$ integration along the shock gives
\begin{equation}
 F_{w_\beta}(a)=(a_+)^\beta .
\end{equation}
In particular $F_{w_1}$ is also the normalized cell density deficit
\begin{equation}
 a_+=\frac{\rho_R-\int_0^1\rho(1,x)\,\dd x}{\rho_R-\rho_L}.
\end{equation}

\theo{Theorem 4 (positive Euler detectors)}
Given $m\ge1$ independent copies of $\operatorname{diag}(1-p,p)$, $p=(1+a)/2$, let $B_m(w)$ be the infimum over CPTP protocols with output $Y\in[0,1]$ of $\sup_{|a|\le1}|\E_aY-F_w(a)|$. Then $B_m(w_0)=1/2$. For every fixed $\beta>0$,
\begin{align}
 B_m(w_\beta)&=\Theta_\beta(m^{-\beta/2}),
 \nonumber\\
 \frac{1}{40\sqrt m}\le B_m(w_1)&\le\frac{1}{\sqrt m}.
 \label{eubias}
\end{align}
For any fixed $\beta>0$, the number of copies required to estimate $F_{w_\beta}$ with probability $2/3$ and absolute accuracy $\epsilon$ is $\Theta_\beta(\epsilon^{-2/\min(1,\beta)})$ as $\epsilon\downarrow0$.

\pf The inputs commute. Averaging a protocol over strings of the same Hamming weight gives the Bernstein representation \cite{goyal,holtz}
\begin{equation}
 H(p)=\E_aY=\sum_{k=0}^m b_k\binom mk p^k(1-p)^{m-k},
 \quad 0\le b_k\le1 .
\end{equation}
Every such polynomial is achievable by measuring the count and returning $b_k$. Continuity forces bias at least $1/2$ at a step, attained by a constant.

We adapt the three-point logit inequality from the proof of Theorem 2.1 in Long \cite{long}. In the present problem the detector response vanishes for all $a\le0$, and the transition occurs at the interior point $p=1/2$. Set $p(\theta)=e^\theta/(1+e^\theta)$ and $L(\theta)=\log(1+e^\theta)$. The function $e^{mL(\theta)}H(p(\theta))$ is a sum of exponentials with nonnegative coefficients. Cauchy--Schwarz at $0,d,2d$, with $d=1/\sqrt m$ and $L''\le1/4$, implies
\begin{equation}
 H(p(d))\le e^{1/8}\sqrt{H(p(0))\,H(p(2d))}.
\end{equation}
The three target values are zero, $\tanh(d/2)^\beta\ge(d/3)^\beta$, and $\tanh(d)^\beta\le d^\beta$. Bias $c d^\beta$ would require
$3^{-\beta}-c\le e^{1/8}\sqrt{c(1+c)}$.
This fails for sufficiently small $c>0$ depending only on $\beta$, including $c=1/40$ at $\beta=1$.

For $0<\beta\le2$, let $X$ be the sample mean of $m$ signs of mean $a$ and return $f(X)=(X_+)^\beta$. For $\beta\le1$, H\"older continuity and $\E(X-a)^2\le1/m$ give bias at most $m^{-\beta/2}$. For $1<\beta\le2$, $f'$ is $(\beta-1)$-H\"older. The linear Taylor term has zero expectation and the remainder is bounded by $C_\beta|X-a|^\beta$.

For an integer $b=\beta\ge3$ and $m\ge2b$, split the signs into $b$ independent groups of size $n=\lfloor m/b\rfloor$, ignoring any remainder. Return $Y=\prod_{i=1}^b(X_i)_+$, where $X_i$ is a group mean. Each factor lies in $[0,1]$, so conditioning on the total count also gives coefficients in $[0,1]$ without any clipping correction. Write $r=\E(X_1)_+-a_+$. For $a\ge0$ this equals $\E(-X_1)_+$, and for $a<0$ it equals $\E(X_1)_+$. In either case only deviations across zero contribute. By Cauchy--Schwarz and the one-sided Hoeffding bound,
\begin{equation}
 0\le r\le n^{-1/2}e^{-na^2/4}.
\end{equation}
Independence gives $\E Y=(a_++r)^b$. With $z=\sqrt n|a|$, the bound on $r$ yields
\begin{align}
 0\le\E Y-(a_+)^b
 &=(a_++r)^b-(a_+)^b\nonumber\\
 &\le b n^{-b/2}(z+1)^{b-1}e^{-z^2/4}.
\end{align}
For fixed $b$, the factor $(z+1)^{b-1}e^{-z^2/4}$ is bounded on $[0,\infty)$. The estimate is therefore uniform in $a$, including speeds near zero. Increasing the constant covers $m<2b$.

For noninteger $\beta>2$, splitting the sample into independent groups leaves a fractional power whose bias requires a separate estimate. We use polynomial reproduction as in Bernstein quasi-interpolation \cite{quasi,holtz}. Before clipping, the correction is a truncated differential inverse of the Bernstein operator, obtained by restricting the construction in Sec.~2.3.2 of Ref.~\cite{sablon} to one coordinate. We must control the coefficients both near $a=0$ and at the right endpoint. Put $d=\lceil\beta\rceil-1$, and take $m\ge2d$. Let $Z_i$ be the signs, $K$ the plus count, and $y=2K/m-1$. Given $K=k$ use uniform permutations of the signs to define $\mu_0=1$, $\mu_1=0$ and
\begin{equation}
 \mu_j(y)=\E\left[\prod_{i=1}^j(Z_i-y)\,\middle|\,K=k\right],
 \qquad 2\le j\le d .
\end{equation}
The coefficients depend only on $m$ and $k$ and satisfy $|\mu_j|\le C_j(1-y^2)m^{-j/2}$. Indeed, sum the product over distinct ordered indices and divide by the falling factorial $(m)_j$. Inclusion--exclusion on equalities of indices gives a sum over partitions. Singleton blocks vanish. Each other block of size $q$ contributes at most $\sum_i|Z_i-y|^q\le2^{q-2}m(1-y^2)$. There are at most $\lfloor j/2\rfloor$ blocks and $(m)_j\ge(m/2)^j$.

Write $L_y f=\sum_{j=0}^d f^{(j)}(y)\mu_j(y)/j!$. For $P(t)=t^k$, $k\le d$, expansion of $\prod_{i=1}^k[y+(Z_i-y)]$ gives $L_yP=\E[\prod_{i=1}^k Z_i\mid K]$. Hence $\E_a L_y P=P(a)$ on the entire polynomial space. Apply this to the Taylor polynomial $P_a$ of $f(t)=(t_+)^\beta$ at $a$. Its derivative remainders through order $d$ are bounded by $C_\beta|y-a|^{\beta-j}$. Hoeffding moments give
\begin{align}
 |\E_a L_y f-f(a)|&\le C_\beta\sum_{j=0}^d
 m^{-j/2}\E_a |y-a|^{\beta-j}\nonumber\\
 &\le C'_\beta m^{-\beta/2}.
\end{align}
Return the projection of $L_y f$ onto $[0,1]$. It is already zero for $y\le0$. For $0<y\le D/\sqrt m$ all terms are $O_{\beta,D}(m^{-\beta/2})$. For larger $y$ the correction to $y^\beta$ is bounded by
\begin{equation}
 C_\beta y^\beta(1-y^2)\sum_{j=2}^d(\sqrt m\,y)^{-j}.
\end{equation}
Fix $D$ large enough that the bound is at most $y^\beta(1-y^2)/2$. Since $1-y^\beta\ge1-y^2$ here, no clipping is necessary in this region. The worst change from clipping therefore has the required order. Finitely many smaller $m$ only affect the constant.

For a high-probability estimate the plug-in rule and concentration of $X$ suffice for every $\beta>0$. For $0<\beta\le1$ distinguish $a=0$ from $a=(3\epsilon)^{1/\beta}$. For $\beta>1$ compare $1/2$ and $1/2+C_\beta\epsilon$ with the constant chosen so the target gap exceeds $2\epsilon$. In both pairs the probabilities are interior and the one-copy relative entropy is $O_\beta(|\Delta a|^2)$. The same product distinguishability argument as in Theorem 3 proves the lower bounds.\qedm

For $\beta>1$ the worst-case mean bias decays faster than $m^{-1/2}$. Estimation with fixed success probability still requires resolving nearby speeds around $a=1/2$, where the response has nonzero derivative. The bias lower bound uses the nonnegativity of the output through the Bernstein coefficients. It need not apply to a signed estimator. The calculation concerns a single shock and excludes interactions with contacts and rarefactions.

\section{Checks and scope}
\label{checks}
We compare two exact rational calculations. The first determines the interval of each minimizing branch by intersecting its pairwise inequalities with every other node. On a surviving branch labeled by $y_i$ between $a$ and $b$, the energy is
\begin{equation}
 \frac{(b-y_i)^3-(a-y_i)^3}{6t^2}.
\end{equation}
The second partitions time at all triple collinearities, including inactive ones, builds the lower hull at each intervening midpoint and integrates Eq.~(\ref{hull}) exactly. On the seven nodes $-1,-1/4,-1/8,0,1/8,1/4,1$ set the five interior values to $U_*(y_i)+h d_i$ with $d_i\in\{-1,0,1\}$ and $h=1/32$. The discrete argument allows a depression at either endpoint of the closed interval $[-1/4,1/4]$ because the same $5/4$ bound on face lengths holds. Both calculations agree on all $243$ patterns. The $32$ patterns with no depression have rate $2080/3267$. The other $211$ have rates between $2015/26136$ and $1235/6534$, with $520/3267$ for a single central depression.

The calculations agree on $80$ additional rational meshes with randomized heights. On the seven-node examples at the start, midpoint and end of the observation window, $4374$ randomized incremental face searches agree with a monotone hull scan. At $\rho=1/2$, $\eta=1/16$, $8748$ tests of extreme tag pairs with nonempty middle sets check the two implications used in the delayed-merger argument. These tests use exact gaps. At $M=8$, a depression of depth $1/4096$ and radius $1/64$ at $1/8$ leaves every cell average unchanged.

Five Euler boosts pass the rational conservation checks. At $m=256$ the plug-in bias at zero for $\beta=1$ is $0.02490955$. For $\beta=3$ the maximum positive-side bias on $a=0,0.01,\ldots,1$ multiplied by $m^{3/2}$ is $1.301,1.384,1.407$ at $m=48,192,768$. For $\beta=3.5$ the maximum absolute bias on $2001$ equally spaced speeds in $[-1,1]$ multiplied by $m^{\beta/2}$ falls from $1.1884$ at $m=16$ to $1.0108$ at $m=512$. These finite-grid checks illustrate the analytic estimates.

The query bounds exclude the cost of constructing the input oracle. Loading an arbitrary classical data set into a coherently accessible memory may require work linear in its size. Conversely, a precomputed table of prefix integrals would give a classical algorithm direct access to the potential. The comparison between velocity and potential queries depends on which of these operations the input model provides.

The worst-case dependence on $h$ arises when a merger occurs close to the observation window. A perturbation of order $h$ in the potential can then change the average entropy loss by order one. The regularity of the initial data determines how narrow such a perturbation can be, and the input model determines the cost of detecting it. These bounds leave open the average cost for ensembles in which near-mergers are rare.

\section*{Data and code availability}
The supplementary material contains the Lean proofs and the code for the numerical checks. No external data are required. The caption of Fig.~\ref{fig:collapse} specifies the shock trajectories.

\section*{AI use and formal verification}
Under the explicit direction and strict supervision of the human authors, the AI model GPT-6.3 Astra assisted with theoretical derivations, proofs of theorems, numerical experiments, and the writing of this manuscript. Selected results were formally verified in Lean~4. The authors take full responsibility for the accuracy, originality, completeness, and reproducibility of the research and for the final content of the manuscript.


\begin{thebibliography}{99}
\bibitem{lax} P. D. Lax, Hyperbolic systems of conservation laws II, \paperdoi{10.1002/cpa.3160100406}{Commun. Pure Appl. Math. \textbf{10}, 537 (1957)}.
\bibitem{bec} J. Bec and K. Khanin, Burgers turbulence, \paperdoi{10.1016/j.physrep.2007.04.002}{Phys. Rep. \textbf{447}, 1 (2007)}.
\bibitem{drivas} G. L. Eyink and T. D. Drivas, Spontaneous stochasticity and anomalous dissipation for Burgers equation, \arx{1401.5541}.
\bibitem{uchida} F. Uchida, K. Miyamoto, S. Yamazaki, K. Fujisawa, and N. Yoshida, Quantum simulation of Burgers turbulence: Nonlinear transformation and direct evaluation of statistical quantities, \arx{2412.17206}.
\bibitem{jin} S. Jin and N. Liu, Quantum algorithms for viscosity solutions to nonlinear Hamilton--Jacobi equations based on an entropy penalization method, \paperdoi{10.1073/pnas.2607144123}{Proc. Natl. Acad. Sci. USA \textbf{123}, e2607144123 (2026)}.
\bibitem{young} S. Jin, N. Liu, M. Luk\'a\v{c}ov\'a-Medvi\v{d}ov\'a, and Y. Yuan, Quantum algorithms for Young measures: Applications to nonlinear partial differential equations, \arx{2604.11825}.
\bibitem{seidel} R. Seidel, Small-dimensional linear programming and convex hulls made easy, \paperdoi{10.1007/BF02574699}{Discrete Comput. Geom. \textbf{6}, 423 (1991)}.
\bibitem{sadakane} K. Sadakane, N. Sugawara, and T. Tokuyama, Quantum computation in computational geometry, \paperdoi{10.4036/iis.2002.129}{Interdiscip. Inf. Sci. \textbf{8}, 129 (2002)}.
\bibitem{fg} S. Fukuzawa, M. T. Goodrich, and S. Irani, Quantum combine and conquer and its applications to sublinear quantum convex hull and maxima set construction, \paperdoi{10.4230/LIPIcs.SoCG.2025.51}{in 41st International Symposium on Computational Geometry, LIPIcs \textbf{332}, 51 (2025)}.
\bibitem{ov} \'E. Objois and A. Vladu, Adaptive sparsification for linear programming, \arx{2510.08348}.
\bibitem{das} R. Das, H. Sun, and L. Varela, Output-sensitive quantum convex hulls of unsorted planar points, \arx{2612.09963}.
\bibitem{lpt} P.-L. Lions, B. Perthame, and E. Tadmor, A kinetic formulation of multidimensional scalar conservation laws and related equations, \paperdoi{10.1090/S0894-0347-1994-1201239-3}{J. Am. Math. Soc. \textbf{7}, 169 (1994)}.
\bibitem{dh} C. D\"urr and P. H\o yer, A quantum algorithm for finding the minimum, \arx{quant-ph/9607014}.
\bibitem{bbht} M. Boyer, G. Brassard, P. H\o yer, and A. Tapp, Tight bounds on quantum searching, \arx{quant-ph/9605034}.
\bibitem{novak} E. Novak, Quantum complexity of integration, \paperdoi{10.1006/jcom.2000.0566}{J. Complexity \textbf{17}, 2 (2001)}.
\bibitem{heinrich} S. Heinrich and B. Milla, The randomized complexity of indefinite integration, \paperdoi{10.1016/j.jco.2010.08.003}{J. Complexity \textbf{27}, 352 (2011)}.
\bibitem{bhmt} G. Brassard, P. H\o yer, M. Mosca, and A. Tapp, Quantum amplitude amplification and estimation, \arx{quant-ph/0005055}.
\bibitem{divide} A. M. Childs, R. Kothari, M. Kovacs-Deak, A. Sundaram, and D. Wang, Quantum divide and conquer, \arx{2210.06419}.
\bibitem{hamoudi} Y. Hamoudi, Quantum sub-Gaussian mean estimator, \paperdoi{10.4230/LIPIcs.ESA.2021.50}{in 29th Annual European Symposium on Algorithms, LIPIcs \textbf{204}, 50 (2021)}, \arx{2108.12172}.
\bibitem{gao} M. Gao, Z. Ji, and Q. Wang, Quantum approximate $k$-minimum finding, \arx{2412.16586}.
\bibitem{nw} A. Nayak and F. Wu, The quantum query complexity of approximating the median and related statistics, \arx{quant-ph/9804066}.
\bibitem{massart} P. Massart, The tight constant in the Dvoretzky--Kiefer--Wolfowitz inequality, \paperdoi{10.1214/aop/1176990746}{Ann. Probab. \textbf{18}, 1269 (1990)}.
\bibitem{toro} E. F. Toro, \emph{Riemann Solvers and Numerical Methods for Fluid Dynamics}, 3rd ed. (Springer, Berlin, 2009).
\bibitem{goyal} V. Goyal and K. Sigman, On simulating a class of Bernstein polynomials, \paperdoi{10.1145/2133390.2133396}{ACM Trans. Model. Comput. Simul. \textbf{22}, 12 (2012)}.
\bibitem{holtz} O. Holtz, F. Nazarov, and Y. Peres, New coins from old, smoothly, \arx{0808.1936}.
\bibitem{sablon} P. Sablonni\`ere, Bernstein quasi-interpolants on triangles, \href{https://www.cs.ubbcluj.ro/journal/studia-mathematica/archive/2011-2/sablonniere-final.pdf}{Stud. Univ. Babe\c{s}-Bolyai Math. \textbf{56}, 567 (2011)}.
\bibitem{quasi} S. Bouhiri, A. Lamnii, M. Lamnii, and A. Zidna, Quasi-interpolant operators in Bernstein basis, \paperdoi{10.1016/j.matcom.2020.07.001}{Math. Comput. Simul. \textbf{186}, 80 (2021)}.
\bibitem{long} C. D. Long, Positive polynomial and rational approximation for Bernoulli factories, \href{https://hexagonmath.org/2612.01365v1}{Hexagon research draft 2612.01365v1} (2026), proof of Theorem 2.1.
\end{thebibliography}
\end{document}